\PassOptionsToPackage{sort&compress}{natbib}
\documentclass[final,5p,times,twocolumn]{elsarticle}
\usepackage{amsmath,amssymb,microtype,flushend}
\usepackage{cancel}
\usepackage[normalem]{ulem}
\usepackage{xcolor}
\definecolor{citeblue}{RGB}{14,77,120}
\usepackage[colorlinks,allcolors=citeblue,
 pdftitle={Discrete teleparallel quantum cosmology},
 pdfauthor={Rudranil Roy and Giovanni Otalora}]{hyperref}
\usepackage{orcidlink}
\usepackage{ulem}
\journal{Physics Letters B}
\makeatletter
\newcommand{\plainemail}[2]{\@eadauthor={#1}\ead{#2}}
\makeatother
\begin{document}
\begin{frontmatter}
\title{Discrete teleparallel quantum cosmology}
\author[uta,uls,uv]{Rudranil Roy\,\orcidlink{0000-0003-3114-419X}}
\plainemail{Rudranil Roy}{rudranil.roy@alumnos.uta.cl}
\author[uta]{Giovanni Otalora\,\orcidlink{0000-0001-6753-0565}}
\plainemail{Giovanni Otalora}{giovanni.otalora@academicos.uta.cl}
\address[uta]{Departamento de F\'isica, Facultad de Ciencias, Universidad de Tarapac\'a, Casilla 7-D, Arica, Chile}
\address[uls]{Departamento de F\'isica, Facultad de Ciencias, Universidad de La Serena, Avenida Cisternas 1200, La Serena, Chile}
\address[uv]{Instituto de F\'isica y Astronom\'ia, Universidad de Valpara\'iso, Gran Breta\~na 1111, Valpara\'iso, Chile}

\begin{abstract}
We develop a formulation of quantum cosmology based on a simplicial discretization of teleparallel gravity, viewed as a gauge theory of the noncompact translation group $\mathrm{T}(4)$. Localized Burgers fluxes through dual faces encode Weitzenb\"ock torsion. In spatially flat Friedmann-Lema\^itre-Robertson-Walker (FLRW) spacetime, the projection of each Burgers vector onto its hinge vanishes. Nevertheless, retaining isotropic inter-hinge cross terms in the squared torsion trace yields a discrete action with the correct classical FLRW normalization. In minisuperspace, the intensive dual-plane Burgers flux is proportional to the canonical momentum conjugate to the extensive hinge area. Polymer regularization of this flux reproduces the form of the effective Friedmann equation of standard loop quantum cosmology without introducing an $\mathrm{SU}(2)$ connection. For ordinary matter, a quantum bounce replaces the Big Bang singularity. To describe local fluctuations beyond the homogeneous vacuum sector of the discrete Wheeler-DeWitt equation, we consider an ensemble of independent simplicial cells with areas uniformly distributed between the Planck area and the square of the present Hubble radius. Averaging zero-point torsion fluctuations over this ensemble suppresses the variance of the local expansion rate by a factor of approximately $10^{-122}$ relative to its value at the bounce. The residual variance scales inversely with the square of the horizon radius and can be of order $\Lambda/3$, depending on the lattice parameters. A covariant minimal-area regulator preserves vacuum Lorentz invariance at one loop. We estimate that the same coarse-graining suppresses both radiative Lorentz violation and quadratic photon dispersion in the expanding universe to levels well below current observational bounds.
\end{abstract}
\end{frontmatter}

\section{Introduction}
\label{sec:intro}

Two of the deepest open problems in gravitational physics are the resolution of the classical Big Bang singularity~\cite{DeWitt:1967yk,Bojowald:2001xe} and the smallness of the observed cosmological constant~\cite{Weinberg:2000yb}. We ask whether the microscopic area scale that enters the critical density at the bounce also controls the suppression of local fluctuations in the expansion rate at late times.

The Teleparallel Equivalent of General Relativity (TEGR) reformulates gravity as a gauge theory of the noncompact translation group $\mathrm{T}(4)$, in which the nontrivial part of the tetrad acts as the translational gauge potential and Weitzenb\"ock torsion serves as its field strength~\cite{Aldrovandi:2013wha,Maluf:2013gaa,deAndrade:2000kr,Arcos:2004tzt}. The theory is invariant under simultaneous local Lorentz transformations of the tetrad and the flat spin connection, and its classical field equations coincide with Einstein's equations~\cite{Krssak:2018ywd}. Extensions include models with internal Planck-scale fibers~\cite{Barbosa:2002mg} and nonuniversal scalar couplings~\cite{Otalora:2026dfu}. Inflationary studies in modified teleparallel gravity~\cite{Cai:2015emx} address primordial black hole production~\cite{Villalobos-Silva:2026deu}, primordial perturbations~\cite{Ubilluz:2026}, and Higgs-like inflation~\cite{Kumar:2025apf}.

On a simplicial complex~\cite{Regge:1961px}, torsion is analogous to the density of dislocations in a crystal~\cite{Kleinert:1989ky}. Pereira and Vargas~\cite{Pereira:2002ff} formulated teleparallel Regge calculus in terms of Burgers vectors measuring the closure failure of loops developed around dual Voronoi polygons. A related construction appears in the three-dimensional Ponzano--Regge model with torsion~\cite{Vargas:2013qla}. The Pereira--Vargas action retains only the component of each Burgers vector parallel to its hinge. In spatially flat Friedmann--Lema\^itre--Robertson--Walker (FLRW) spacetime, each Burgers vector lies in the dual plane. The sum of isolated hinge contributions therefore vanishes even when the continuum torsion scalar is nonzero.

In standard loop quantum cosmology (LQC), holonomy regularization of the $\mathrm{SU}(2)$
Ashtekar--Barbero connection yields an effective Friedmann equation that replaces the initial singularity with a quantum bounce for ordinary matter~\cite{Bojowald:2001xe,Ashtekar:2006wn,Ashtekar:2011ni,Taveras:2008ke}. In the classical FLRW reduction, the signed Burgers flux per unit area of a comoving timelike dual face equals the Hubble rate. This makes the flux a natural candidate for polymer regularization~\cite{Corichi:2007tf,Ashtekar:2002sn}. Related studies have explored nonminimally coupled inflation in LQC~\cite{Roy:2026vwx} and bouncing cosmologies with torsion in the Lorentzian path-integral approach~\cite{Mondal:2023cxx}.

Causal-set models suggest that fluctuations in the cosmological constant have a characteristic amplitude proportional to the inverse square of the horizon radius~\cite{Sorkin:2007bd,Ahmed:2002mj}. Motivated by gravitational thermodynamics~\cite{Padmanabhan:2009vy,Padmanabhan:2014nca} and models with a zero-point length~\cite{deCordoba:2023nnw,Mondal:2020zet}, we investigate whether local torsion fluctuations can generate a comparable scale.

In this Letter, we develop a unified discrete teleparallel quantum cosmology grounded in the $\mathrm{T}(4)$ gauge structure of TEGR. We first sum the contributions of distinct hinges to the torsion trace. Squaring this sum generates the cross terms that reproduce the classical FLRW kinetic term. At fixed elementary area, the macroscopic spatial hinge area is proportional to the physical volume. In minisuperspace, the intensive dual-plane Burgers flux is proportional to the canonical momentum conjugate to this area. We derive the discrete Wheeler--DeWitt (WdW) constraint and recover the form of the effective LQC Friedmann equation by polymer regularization of the flux, without introducing an $\mathrm{SU}(2)$ connection.

The homogeneous constraint alone does not specify the statistics of local fluctuations. We therefore introduce an ensemble of independent simplicial cells. With a uniform measure over cell areas, the variance of the local expansion rate scales inversely with the square of the horizon radius. For a Planck-scale minimum area and a cutoff set by the present Hubble radius, the variance is reduced relative to its minimum area value by a factor of order~$10^{-122}$. Finally, we examine vacuum Lorentz symmetry at one loop~\cite{Collins:2004bp,Rovelli:2002vp} and compare our estimates of photon dispersion~\cite{Gambini:1998it,Alfaro:2001rb} with bounds from gamma-ray bursts~\cite{Amelino-Camelia:1997ieq,Ackermann:2009aa}. We use the metric signature $(-,+,+,+)$ and natural units $\hbar=c=1$ in statistical and phenomenological estimates.

\section{Teleparallel gauge structure and discrete FRW action}
\label{sec:tegr_discrete}

In the gauge formulation of TEGR, localizing spacetime translations introduces a gauge potential $B^a{}_\mu$ into the tetrad field,
\begin{equation}
    h^a{}_\mu = \partial_\mu x^a + \omega^a{}_{b\mu} x^b + B^a{}_\mu ,
    \label{eq:tetrad_gauge}
\end{equation}
with metric $g_{\mu\nu} = \eta_{ab} h^a{}_\mu h^b{}_\nu$ and a metric-compatible spin connection $\omega^a{}_{b\mu}$ of identically vanishing curvature, $R^a{}_{b\mu\nu}(\omega) \equiv 0$. The translational field strength is the torsion 2-form $T^a = dh^a + \omega^a{}_b \wedge h^b$. On a simply connected patch with a parallel frame, we select the Weitzenb\"ock gauge $\omega^a{}_{b\mu} = 0$ (while the Levi-Civita connection of the same metric retains nonzero curvature)~\cite{Aldrovandi:2013wha,Krssak:2018ywd}, so that
\begin{equation}
    T^a{}_{\mu\nu} = \partial_\mu h^a{}_\nu - \partial_\nu h^a{}_\mu = \partial_\mu B^a{}_\nu - \partial_\nu B^a{}_\mu .
    \label{eq:weitzenbock_torsion}
\end{equation}
Defining the torsion trace $v_\mu \equiv T^\nu{}_{\nu\mu}$ and torsion scalar
\begin{equation}
    T = \frac{1}{4} T_{\rho\mu\nu} T^{\rho\mu\nu} + \frac{1}{2} T_{\rho\mu\nu} T^{\nu\mu\rho} - v_\mu v^\mu ,
    \label{eq:torsion_scalar}
\end{equation}
the Levi-Civita Ricci scalar satisfies $\mathring{R} = -T + \frac{2}{h}\partial_\mu(h v^\mu)$ with $h = \sqrt{-g}$.

Up to a boundary term, TEGR is governed by~\cite{Maluf:2013gaa,Krssak:2018ywd}
\begin{equation}
    \mathcal{S}_{\mathrm{TEGR}} = -\frac{1}{16\pi G}\int d^4x\, h\, T ,
    \label{eq:tegr_action}
\end{equation}
which gives $T = 6H^2$ and $L_{\mathrm{grav}} = -3VH^2/(8\pi G)$ for a spatially flat FRW region of unit comoving volume ($V = a^3$).

On a simplicial lattice~\cite{Regge:1961px,Pereira:2002ff}, dislocations are localized on 2-dimensional hinges $\Sigma_d$ with orthogonal dual Voronoi faces $\Sigma_d^*$ bounded by $\Gamma = \partial\Sigma_d^*$. Adopting the oriented area element $d\Sigma^{*\alpha\beta} \equiv \frac{1}{2}\,dx^\alpha \wedge dx^\beta$, Stokes' theorem yields the Burgers vector measuring the closure failure of $\Gamma$
\begin{equation}
    b^a = \int_{\Sigma^*} T^a{}_{\alpha\beta}\, d\Sigma^{*\alpha\beta} = \oint_\Gamma B^a{}_\nu\, dx^\nu , \qquad b^\mu = h_a{}^\mu b^a .
    \label{eq:burgers_flux}
\end{equation}
Around a loop enclosing a defect $b^\mu$, the Abelian translation generators $P_a$ induce the finite translational holonomy (with $\hbar = 1$)
\begin{equation}
    T(b) = \exp\!\left(-i b^\mu h^a{}_\mu P_a\right) = \exp\!\left(-i \int_{\Sigma^*} P_a T^a{}_{\alpha\beta}\, d\Sigma^{*\alpha\beta}\right).
    \label{eq:finite_holonomy}
\end{equation}
In 4 dimensions, each dual cell has hybrid volume reduces to
\begin{equation}
    \Omega_d = \frac{2}{D(D-1)}\Sigma_d \Sigma_d^* \xrightarrow{D=4} \frac{1}{6}\Sigma_d \Sigma_d^* .
    \label{eq:hybrid_vol}
\end{equation}

The discrete local simplical torsion is given by \footnote{For an isolated hinge $d$, the simplicial torsion is
$T_{(d)}{}^\rho{}_{\mu\nu}
= \lambda_d b_{(d)}^\rho U_{(d)\mu\nu}$,
where $\lambda_d=\sqrt{D(D-1)}/\Sigma_d^*$ and
$U_{(d)\mu\nu}U_{(d)}^{\mu\nu}=2\epsilon_d$
($\epsilon_d=+1$ for spacelike and $-1$ for timelike
dual planes). Decomposing the Burgers vector into components
parallel and orthogonal to the hinge,
$b_{(d)}^\rho=b_{(d)\parallel}^\rho+b_{(d)\perp}^\rho$,
the three terms in Eq.~\eqref{eq:torsion_scalar} give
$T_{(d)}=\epsilon_d\lambda_d^2
[\tfrac12 b_{(d)\parallel}^2+
(\tfrac12+\tfrac12-1)b_{(d)\perp}^2]$.
Thus, the dual-plane contribution cancels identically.} 
\begin{equation}
    T_{(d)} = \frac{1}{2}\epsilon_d \frac{D(D-1)}{(\Sigma_d^*)^2} b_{(d)\parallel}^2 \implies \Omega_d T_{(d)} = \epsilon_d \left(\frac{b_{(d)\parallel}^2}{\Sigma_d^*}\right)\Sigma_d ,
    \label{eq:pv_single}
\end{equation}
which recovers the single-hinge Pereira--Vargas action~\cite{Pereira:2002ff,Vargas:2013qla} retaining strictly hinge-parallel (screw-type) defects.

In spatially flat FLRW spacetime, however, the Weitzenb\"ock coframe $e^0 = N dt$, $e^i = a(t)\,dx^i$ yields pure vector torsion: $T^0 = 0$, $T^i = H\, e^0 \wedge e^i$. Across any dual 2-plane $\Sigma_d^* = \mathrm{span}(u,v)$, the Burgers flux $b^a \propto T^a{}_{bc} u^b v^c = H(u^0 v^a - v^0 u^a)$ lies strictly inside $\Sigma_d^*$ (its $a=0$ component vanishes). Hence $b_{(d)\parallel} = 0$ on every non-null hinge, and the single-hinge sum~\eqref{eq:pv_single} vanishes identically on flat FLRW.

The nonzero cosmological action arises instead from \emph{inter-hinge cross-terms} in $-v_\mu v^\mu$. We restrict our analysis to the physically observed $4D$ spacetime region. In a $4D$ FLRW cellular region, three mutually orthogonal timelike dual planes $(0,i)$ ($i=1,2,3$) coexist with total torsion $T^\rho{}_{\mu\nu} = \sum_{i=1}^3 \tau_{(i)} e_i^\rho U_{(0i)\mu\nu}$, where $U_{(0i)\mu\nu} = e^0_\mu e^i_\nu - e^i_\mu e^0_\nu$ ($\epsilon = -1$) and $\tau_{(i)} = b_{(i)}^i / \Sigma_{(i)}^*$ is the dual-plane flux density. While the first two contractions in Eq.~\eqref{eq:torsion_scalar} remain diagonal in $i$ and cancel the diagonal pieces of $-v_\mu v^\mu$, all three traces align along $e^0_\mu$, $v_\mu = -(\tau_{(1)} + \tau_{(2)} + \tau_{(3)}) e^0_\mu$. Squaring $v_\mu$ isolates the pairwise cross-terms:
\begin{equation}
    T = 2\sum_{1\le i < j \le 3} \tau_{(i)}\tau_{(j)} = 2\sum_{1\le i < j \le 3} \frac{b_{(i)}^i}{\Sigma_{(i)}^*} \frac{b_{(j)}^j}{\Sigma_{(j)}^*} .
    \label{eq:cross_terms}
\end{equation}
Under spatial isotropy ($\tau_{(i)} = b_d/\Sigma_d^*$), $T = 6 b_d^2 / (\Sigma_d^*)^2$. Substituting into Eq.~\eqref{eq:tegr_action} and partitioning the spacetime 4-volume into dual cells~\eqref{eq:hybrid_vol}, the factor $1/6$ cancels the cross-term multiplicity $6$ identically:
\begin{equation}
    \mathcal{S}_{\mathrm{FRW}} = -\frac{1}{16\pi G}\sum_d \Omega_d \left(6\frac{b_d^2}{(\Sigma_d^*)^2}\right) = -\frac{1}{16\pi G}\sum_d \left(\frac{b_d^2}{\Sigma_d^*}\right)\Sigma_d .
    \label{eq:discrete_frw_action}
\end{equation}
Thus Eq.~\eqref{eq:discrete_frw_action} shares the algebraic form of the Pereira--Vargas action, but $b_d$ is the signed \emph{dual-plane} flux coupled via isotropic trace cross-terms, and the minus sign follows directly from Eq.~\eqref{eq:tegr_action}.

\section{FRW minisuperspace and discrete Wheeler--DeWitt equation}
\label{sec:frw_wdw}

Introduce a fundamental minimal length $l_0$, fixing the primary spatial hinge area to the quantum $\Sigma_d = l_0^2$~\cite{Rovelli:1993vu} and the timelike dual area to $\Sigma_d^* = \gamma l_0^2$, where $\gamma > 0$ is a dimensionless aspect ratio defining the elementary proper-time step $\Delta t = \gamma l_0$ (at unit lapse $N=1$). From Eq.~\eqref{eq:hybrid_vol}, each cell carries 4-volume $\Omega_d = \Delta t\, V_d = \frac{1}{6}\gamma l_0^4$ and spatial 3-volume $V_d = \frac{1}{6} l_0 \Sigma_d$. Defining the extensive macroscopic hinge area $\Sigma = \sum_{\mathrm{dis}} \Sigma_d = N_h l_0^2$ over a unit comoving domain ($V = a^3$), we obtain
\begin{equation}
    V = \sum_{\mathrm{dis}} V_d = \frac{l_0}{6}\Sigma , \qquad H \equiv \frac{\dot{a}}{Na} = \frac{\dot{V}}{3NV} = \frac{\dot{\Sigma}}{3N\Sigma} .
    \label{eq:vol_hubble}
\end{equation}
At fixed $l_0$, cosmic expansion changes the number of elementary hinges $N_h$, with $\dot{\Sigma}$ acting on this coarse-grained count. By homogeneity and isotropy, every dual face experiences the same intensive signed Burgers flux,
\begin{equation}
    b_d = b = H \Sigma_d^* = \gamma H l_0^2 = \gamma \frac{\dot{\Sigma} l_0^2}{3N\Sigma} .
    \label{eq:burgers_hubble}
\end{equation}

Dividing the single-slice contribution of Eq.~\eqref{eq:discrete_frw_action} by $\Delta t = \gamma l_0$ and factoring out the uniform $b^2$ gives the minisuperspace Lagrangian $L = -\frac{b^2 \Sigma}{16\pi G \gamma^2 l_0^3}$. Substituting Eq.~\eqref{eq:burgers_hubble} cancels both powers of $\gamma$; restoring the lapse $N$ ($d\tau = N dt$), we find
$L_{\mathrm{grav}} = -\frac{l_0}{144\pi G}\frac{\dot{\Sigma}^2}{N\Sigma} = -\frac{3NVH^2}{8\pi G}$, reproducing the exact classical flat-FRW normalization.

The momentum conjugate to $\Sigma$ and its relation to the intensive Burgers flux is
\begin{equation}
    P_\Sigma = \frac{\partial L_{\mathrm{grav}}}{\partial \dot{\Sigma}} = -\frac{l_0}{72\pi G}\frac{\dot{\Sigma}}{N\Sigma} , \qquad b = -24\pi G \gamma l_0 P_\Sigma ,
    \label{eq:canonical_pair}
\end{equation}
with $\{\Sigma, P_\Sigma\} = 1$. Thus localized translational defects act directly as the canonical momentum driving spatial expansion. Performing the Legendre transform $P_\Sigma \dot{\Sigma} - L_{\mathrm{grav}} = N \mathcal{C}_{\mathrm{grav}}$ yields the gravitational Hamiltonian constraint:
\begin{equation}
    \mathcal{C}_{\mathrm{grav}} = -\frac{36\pi G \Sigma}{l_0} P_\Sigma^2 = -\frac{\Sigma b^2}{16\pi G \gamma^2 l_0^3} .
    \label{eq:super_ham}
\end{equation}
No spatial curvature potential appears because we consider the flat ($k=0$) sector. We set $N=1$ below.

Promoting $(\Sigma, P_\Sigma)$ to operators with $[\hat{\Sigma}, \hat{P}_\Sigma] = i\hbar$ and choosing the ordering $\hat{\mathcal{C}}_{\mathrm{grav}} = -\frac{36\pi G}{l_0}\hat{\Sigma}\hat{P}_\Sigma^2$, the continuum vacuum constraint on $\Sigma > 0$ reduces to $\partial_\Sigma^2 \psi(\Sigma) = 0$. Postulating the discrete area spectrum $\Sigma_n = n l_0^2$ ($n \in \mathbb{N}_0$)~\cite{Rovelli:1993vu} and replacing $\partial_\Sigma^2$ on the lattice interior by the central second difference yields the discrete Wheeler--DeWitt equation for the coefficients $\psi_n \equiv \langle n | \Psi \rangle$
\begin{equation}
    \psi_{n+1} - 2\psi_n + \psi_{n-1} = 0 \quad (n \ge 1), \qquad \psi_0 = 0 ,
    \label{eq:wdw_discrete}
\end{equation}
where we imposed the DeWitt boundary condition at the singular configuration $\Sigma_0 = 0$~\cite{DeWitt:1967yk,Bojowald:2001xe}. The solution is $\psi_n = C_2 n$ (which has divergent kinematical counting norm prior to deparametrization). On area eigenstates $|n\rangle$, Eq.~\eqref{eq:vol_hubble} gives the scale-factor spectrum
\begin{equation}
    \hat{a}|n\rangle = \left(\frac{l_0 \hat{\Sigma}}{6}\right)^{1/3}|n\rangle = l_0\left(\frac{n}{6}\right)^{1/3}|n\rangle .
    \label{eq:scale_op}
\end{equation}
From Eqs.~\eqref{eq:burgers_hubble} and \eqref{eq:canonical_pair}, the Hubble operator is $\hat{H} = -\frac{24\pi G}{l_0}\hat{P}_\Sigma$, independent of $\gamma$. Since the vacuum constraint enforces $\hat{P}_\Sigma^2 \psi = 0$ for $\Sigma > 0$, global vacuum solutions satisfy $\langle \hat{H}^2 \rangle_{\mathrm{global}} = 0$, exhibiting the frozen formalism of pure vacuum minisuperspace.

\section{Polymer quantization and the teleparallel Big Bounce}
\label{sec:polymer}

Because the translation group $\mathrm{T}(4)$ is non-compact ($b \in \mathbb{R}$), continuous differential operators for $b$ are ill-defined on a discrete geometric lattice. Following polymer quantization (Bohr compactification)~\cite{Ashtekar:2002sn,Corichi:2007tf}, we replace $b$ by its finite holonomy shift operators
\begin{equation}
    \hat{U}_\mu = \exp\!\left(i\frac{\mu b}{l_0}\right),
    \label{eq:polymer_shift}
\end{equation}
where $\mu > 0$ is a dimensionless lattice-step parameter. Applying the central second-order finite difference regularization~\cite{Ashtekar:2006wn},
\begin{equation}
    b^2 \longrightarrow \frac{l_0^2}{\mu^2}\left[2 - \hat{U}_\mu - \hat{U}_{-\mu}\right] = \frac{4l_0^2}{\mu^2}\sin^2\!\left(\frac{\mu b}{2 l_0}\right).
    \label{eq:poly_b2}
\end{equation}
Crucially, the sine emerges here strictly as a discrete lattice regularization of a non-compact translational generator, without invoking $\mathrm{SU}(2)$ rotations.

Substituting Eq.~\eqref{eq:poly_b2} into Eq.~\eqref{eq:super_ham} and coupling to a homogeneous matter sector of energy density $\rho$ and pressure $p$ with $\mathcal{H}_{\mathrm{matter}} = \rho V = \frac{\rho l_0 \Sigma}{6}$ (from Eq.~\eqref{eq:vol_hubble}), the total effective constraint $\mathcal{H}_{\mathrm{grav}}^{\mathrm{eff}} + \mathcal{H}_{\mathrm{matter}} = 0$ reads
\begin{equation}
    -\frac{\Sigma}{4\pi G \mu^2 \gamma^2 l_0}\sin^2\!\left(\frac{\mu b}{2 l_0}\right) + \frac{\rho l_0 \Sigma}{6} = 0 .
    \label{eq:eff_constraint}
\end{equation}
For $\Sigma > 0$, $\Sigma$ cancels identically, bounding the energy density by the critical bounce density $\rho_c$:
\begin{equation}
    \sin^2\!\left(\frac{\mu b}{2 l_0}\right) = \frac{\rho}{\rho_c} , \qquad \rho_c = \frac{3}{2\pi G \mu^2 \gamma^2 l_0^2} .
    \label{eq:rho_c}
\end{equation}

Using Eq.~\eqref{eq:canonical_pair} ($\partial/\partial P_\Sigma = -24\pi G\gamma l_0\, \partial/\partial b$), Hamilton's equation $\dot{\Sigma} = \{\Sigma, \mathcal{H}_{\mathrm{tot}}^{\mathrm{eff}}\} = \partial \mathcal{H}_{\mathrm{grav}}^{\mathrm{eff}}/\partial P_\Sigma$~\cite{Taveras:2008ke} yields
\begin{equation}
    \begin{split}
        \dot{\Sigma} &= \frac{6\Sigma}{\mu\gamma l_0}\sin\!\left(\frac{\mu b}{2l_0}\right)\cos\!\left(\frac{\mu b}{2l_0}\right) \\
        \implies H &= \frac{2}{\mu\gamma l_0}\sin\!\left(\frac{\mu b}{2l_0}\right)\cos\!\left(\frac{\mu b}{2l_0}\right).
    \end{split}
    \label{eq:eff_H}
\end{equation}
Squaring Eq.~\eqref{eq:eff_H}, substituting $\sin^2(\mu b/2l_0) = \rho/\rho_c$ and $\cos^2(\mu b/2l_0) = 1 - \rho/\rho_c$, and eliminating $(\mu\gamma l_0)^{-2} = \frac{2\pi G}{3}\rho_c$ via Eq.~\eqref{eq:rho_c} gives the effective teleparallel Friedmann equation:
\begin{equation}
    H^2 = \frac{8\pi G}{3}\rho\left(1 - \frac{\rho}{\rho_c}\right).
    \label{eq:eff_friedmann}
\end{equation}
Equation~\eqref{eq:eff_friedmann} reproduces the functional form of the effective Friedmann equation of standard LQC~\cite{Ashtekar:2006wn,Ashtekar:2011ni}. Here, the quadratic correction originates from the polymer regularization of the translational Burgers flux, without introducing an $\mathrm{SU}(2)$ connection. This agreement at the background level does not imply equivalence of the underlying quantum theories.

Using matter conservation $\dot{\rho}=-3H(\rho+p)$,
we obtain $\dot{H}=-4\pi G(\rho+p)(1-2\rho/\rho_c)$.
At $\rho=\rho_c$, $H=0$ and $\dot{H}>0$ for ordinary
matter ($\rho_c+p_c>0$), yielding a smooth quantum bounce.
The classical Friedmann equation is recovered for
$\rho\ll\rho_c$ and any $\gamma>0$, while
$\rho_c\propto(\mu\gamma l_0)^{-2}$ diverges as
$\gamma\to0$ at fixed $\mu$ and $l_0$.

\section{Local ensemble fluctuations and the cosmological constant}
\label{sec:local}

To extract nonzero vacuum fluctuations beyond the global constraint $\langle \hat{H}^2 \rangle_{\mathrm{global}} = 0$, we adopt a local statistical description motivated by emergent gravitational thermodynamics~\cite{Padmanabhan:2009vy,Padmanabhan:2014nca}. Decomposing the macroscopic geometry into $N$ localized simplicial cells ($\mathcal{H}_{\mathrm{tot}} = \bigotimes_{d=1}^N \mathcal{H}_d$), we model the late-time universe as a canonical ensemble of independent cells spanning areas $l^2 \in [l_0^2, L^2]$ up to the infrared causal horizon $L \sim R_H$.

Working in natural units ($\hbar = c = 1$), we assign each localized simplex $d$ the positive-definite Euclidean defect weight corresponding to Eq.~\eqref{eq:discrete_frw_action} with $\gamma = \Sigma_d^*/\Sigma_d$:
\begin{equation}
    S_E^{(d)} = \frac{1}{16\pi G}\left(\frac{b_d^2}{\Sigma_d^*}\right)\Sigma_d = \alpha b_d^2 , \qquad \alpha \equiv \frac{1}{16\pi G\gamma} .
    \label{eq:euclid_action}
\end{equation}
For an active spatial component $b_d^j$ spanning a dual cell area $\gamma l^2$, the local kinematic relation~\eqref{eq:burgers_hubble} gives $H_d = b_d^j / (\gamma l^2)$, hence $H_d^2 = (b_d^j)^2 / (\gamma^2 l^4)$.

At the ultraviolet minimal configuration ($l = l_0$), the local partition function is the Gaussian $Z_d^{(j)} = \int_{-\infty}^{+\infty} db_d^j\, e^{-\alpha (b_d^j)^2} = \sqrt{\pi/\alpha}$. By parity symmetry $\langle H_d \rangle = 0$ (consistent with $H=0$ at the symmetric turning point $\rho = \rho_c$), whereas the zero-point variance of the local expansion rate is strictly positive and finite:
\begin{equation}
    \begin{split}
        \langle H_d^2 \rangle_{\mathrm{QB}} \equiv H_{BB}^2 &= \frac{1}{\gamma^2 l_0^4}\frac{\int_{-\infty}^{+\infty} (b_d^j)^2 e^{-\alpha(b_d^j)^2} db_d^j}{Z_d^{(j)}} \\
        &= \frac{1}{2\alpha\gamma^2 l_0^4} = \frac{8\pi G}{\gamma l_0^4} .
    \end{split}
    \label{eq:H_BB}
\end{equation}
This sets a finite Planckian fluctuation scale regulated by both $l_0^2$ and the temporal step $\Delta t = \gamma l_0$.

In the expansive late-time universe, treating the coarse-grained cell area $l^2$ as a continuous thermodynamic variable with uniform measure $d(l^2) = l_0^2 dn$ on $[l_0^2, L^2]$ yields the partition function and observable numerator
\begin{align}
        Z_d^{(j)} &= \int_{l_0^2}^{L^2} d(l^2) \int_{-\infty}^{+\infty} db_d^j\, e^{-\alpha(b_d^j)^2} = \sqrt{\frac{\pi}{\alpha}}\,(L^2 - l_0^2) , \label{eq:Z_late}\\
    \mathcal{N} &= \frac{1}{\gamma^2}\int_{l_0^2}^{L^2} \frac{d(l^2)}{l^4} \int_{-\infty}^{+\infty} db_d^j\, (b_d^j)^2 e^{-\alpha(b_d^j)^2} \nonumber\\
    &= \frac{1}{2\alpha\gamma^2}\sqrt{\frac{\pi}{\alpha}}\,\frac{L^2 - l_0^2}{l_0^2 L^2} .
    \label{eq:N_late}
\end{align}
Dividing Eq.~\eqref{eq:N_late} by Eq.~\eqref{eq:Z_late}, the phase-space factor $(L^2 - l_0^2)$ cancels identically, giving the exact UV-to-IR scaling law:
\begin{equation}
    \langle H_d^2 \rangle_{\mathrm{today}} = \frac{\mathcal{N}}{Z_d^{(j)}} = \frac{8\pi G}{\gamma l_0^2 L^2} = H_{BB}^2 \left(\frac{l_0}{L}\right)^2 .
    \label{eq:H_today}
\end{equation}
Identifying $l_0 \sim l_P \sim 10^{-35}\,\mathrm{m}$ and $L \sim R_H \sim 10^{26}\,\mathrm{m}$ yields the suppression factor
\begin{equation}
    \left(\frac{l_0}{L}\right)^2 \approx 10^{-122} \implies \langle H_d^2 \rangle_{\mathrm{today}} \sim 10^{-122} H_{BB}^2 \sim \frac{\Lambda}{3} \sim 10^{-52}\,\mathrm{m}^{-2} ,
    \label{eq:lambda_scale}
\end{equation}
recovering the characteristic Sorkin causal-set scaling~\cite{Sorkin:2007bd,Ahmed:2002mj}. Both $H_{BB}^2$ and $\langle H_d^2 \rangle_{\mathrm{today}}$ scale inversely with $\gamma$—confirming that regulating local torsion fluctuations requires discrete temporal stepping ($\gamma > 0$)—while their dimensionless ratio $(l_0/L)^2$ is strictly independent of $\gamma$ and $G$. Choosing $\gamma = 1$ gives an isotropic Planck-scale lattice ($c\Delta t = l_0$). Note that translating this local residual variance into an effective macroscopic dark-energy source with equation of state $w_\Lambda \approx -1$ ultimately requires a coarse-graining prescription specifying how the horizon-scale ensemble couples to the averaged Friedmann and Raychaudhuri equations.

\section{Radiative Lorentz invariance and photon propagation}
\label{sec:pheno}

A fundamental question in discrete approaches to quantum gravity is whether spacetime discreteness is compatible with the observed Lorentz invariance of low-energy physics. In particular, microscopic violations of Lorentz symmetry may generate unsuppressed radiative corrections~\cite{Collins:2004bp} or accumulate over cosmological distances, leading to observable modifications of photon propagation~\cite{Gambini:1998it,Alfaro:2001rb, Amelino-Camelia:1997ieq,Ackermann:2009aa}. We therefore examine both effects within our discrete teleparallel framework and investigate the role of cosmological coarse-graining in suppressing them.

\subsection{Radiative Lorentz invariance}

In the Yukawa model $\mathcal{L}_{\mathrm{int}}=-g\phi\bar{\psi}\psi$ analyzed by Collins \emph{et al.} (CPSUV)~\cite{Collins:2004bp}, dimension-4 Lorentz violation in the scalar pole condition $p^2+m^2+\Pi(p)=0$ is measured by $\xi\equiv[(\partial_{p^0}^2+\partial_{p^1}^2)\Pi_1(p)]_{p=0}$. The one-loop fermion contribution is given by
\begin{equation}
    \xi = 16g^2 \int \frac{d^4k}{(2\pi)^4 i}
    \frac{[(k^0)^2+(k^1)^2](3M^2-k^2)}
    {(k^2+M^2-i\epsilon)^4}.
    \label{eq:cpsuv_int}
\end{equation}
Introducing a preferred-frame spatial momentum cutoff $f(|\vec{k}|/\Lambda)$ produces an unsuppressed, cutoff-independent anomaly $\xi_{\mathrm{grid}} = \frac{g^2}{6\pi^2}[1 + 2\int_0^\infty dx\, x (f'(x))^2] \sim 10^{-2}$, violating experimental bounds ($\Delta c/c < 10^{-20}$)~\cite{Collins:2004bp}.

Within discrete TEGR, the Weitzenb\"ock choice $\omega = 0$ is merely a gauge fixing of the locally Lorentz-invariant action~\eqref{eq:tegr_action}~\cite{Krssak:2018ywd}, and a discrete area eigenvalue spectrum $\{\Sigma_n = n l_0^2\}$ does not select a preferred inertial frame~\cite{Rovelli:2002vp}. Imposing the invariant minimal area $l_0^2$ as a lower cutoff on the Euclidean Schwinger proper-time parameter $s \ge l_0^2$ yields the $SO(4)$-invariant regulator $f_{\mathrm{Voronoi}}(k_E^2, M^2) = \exp[-l_0^2(k_E^2 + M^2)]$. Under the Wick rotation $k^0=ik_4$, we have $k^2=k_E^2$ and $(k^0)^2+(k^1)^2=k_1^2-k_4^2$. Introducing four-dimensional hyperspherical coordinates $(k_E,\psi,\theta,\phi)$, the regulated integral in Eq.~\eqref{eq:cpsuv_int} factorizes into a convergent radial integral and an angular integral over $S^3$, given by
\begin{equation}
    \begin{split}
        \Omega_{\mathrm{angular}} &= \int_0^{2\pi}\!\! d\phi \int_0^\pi\!\! \sin\theta\, d\theta \int_0^\pi\!\! \sin^2\psi\, (\sin^2\psi\cos^2\theta - \cos^2\psi)\, d\psi \\
        &= 2\pi\!\left(\frac{\pi}{4} - \frac{\pi}{4}\right) = 0 .
    \end{split}
    \label{eq:omega_zero}
\end{equation}
Because the full regulated self-energy $\Pi_{1,\mathrm{reg}}(p_E^2)$ depends solely on $p_E^2$, derivatives acting on the regulator also cancel, giving $\xi_{\mathrm{tele}} \equiv 0$ identically in vacuum ($H=0$).

In the expanding universe ($H_0 \neq 0$), the cosmic frame is physically selected by the background expansion. The fractional polymer holonomy deformation relative to the continuum Hamiltonian is
\begin{equation}
    \delta_{\mathrm{poly}}^{(d)} \equiv 1 - \left[\frac{\sin(\gamma\mu H_d l_0/2)}{\gamma\mu H_d l_0/2}\right]^2 \simeq \frac{1}{12}\gamma^2\mu^2 l_0^2 H_d^2 .
    \label{eq:delta_poly}
\end{equation}
Averaging over the late-time ensemble~\eqref{eq:H_today} gives $\langle \delta_{\mathrm{poly}}^{(d)} \rangle_{\mathrm{today}} = \frac{2\pi\gamma\mu^2}{3}(G/l_0^2)(l_0/L)^2$. Estimating the induced cosmological shift as $\Delta\xi_{\mathrm{cosmo}} \sim \langle \delta_{\mathrm{poly}}^{(d)} \rangle_{\mathrm{today}}\,\xi_{\mathrm{grid}}$ with $l_0 = l_P$ and $\mu,\gamma \sim \mathcal{O}(1)$ yields $\Delta\xi_{\mathrm{cosmo}} \sim 10^{-124}$, i.e., $(\Delta c/c)_{\mathrm{today}} \sim 10^{-124} \ll 10^{-20}$.

\subsection{Achromatic photon propagation}

First, the minisuperspace shift operator $\hat{U}_\mu = \exp(i\mu b/l_0)$ depends exclusively on the background gravitational Burgers variable $b = \gamma H l_0^2$ and not on the photon wavevector $k = \omega/c$; thus background polymerization induces no tree-level frequency dispersion.

Second, modeling micro-lattice propagation of a monochromatic wave along axis $j$ via the simplicial translational holonomies $T(\pm b_d) = \exp(\mp i b_d^j k)$ from Eq.~\eqref{eq:finite_holonomy}, the symmetric second-order lattice momentum operator is
\begin{equation}
    \begin{split}
        P_{\mathrm{eff}}^2(k) &= \frac{1}{(b_d^j)^2}\left[2I - T(b_d) - T(-b_d)\right] \\
        &= k^2\left[1 - \frac{1}{12}(b_d^j)^2 k^2 + \mathcal{O}(k^4)\right].
    \end{split}
    \label{eq:peff}
\end{equation}
All odd powers of $k$ cancel identically (reinforced by Gaussian parity $\langle (b_d^j)^{2m+1} \rangle = 0$), removing linear $\mathcal{O}(\omega l_0)$ dispersion. Taking $\omega^2/c^2 = \langle P_{\mathrm{eff}}^2(k) \rangle$ yields the group velocity
\begin{equation}
    v_g(\omega) = \frac{\partial\omega}{\partial k} = c\left[1 - \frac{1}{8c^2}\langle (b_{d,\mathrm{eff}}^j)^2 \rangle\, \omega^2\right].
    \label{eq:vg}
\end{equation}
Whereas an un-coarse-grained UV lattice ($\langle (b_d^j)^2 \rangle_{\mathrm{QB}} = 8\pi\gamma l_0^2$) would induce Planck-scale quadratic delays and rapid phase decoherence, a short-wavelength photon traversing an elementary subcell $l_0^2$ within a coarse-grained domain of area $l^2$ probes the rescaled local defect $b_{d,\mathrm{eff}}^j = b_d^j(l_0^2/l^2) = \gamma H_d l_0^2$. By Eq.~\eqref{eq:H_today}, its late-time variance is
\begin{equation}
    \langle (b_{d,\mathrm{eff}}^j)^2 \rangle_{\mathrm{today}} = \gamma^2 l_0^4 \langle H_d^2 \rangle_{\mathrm{today}} = 8\pi\gamma l_0^2 \left(\frac{l_0}{L}\right)^2 .
    \label{eq:beff_var}
\end{equation}
Substituting Eq.~\eqref{eq:beff_var} into Eq.~\eqref{eq:vg} yields the doubly suppressed dispersion
\begin{equation}
    \left|\frac{\Delta v_g(\omega)}{c}\right|_{\mathrm{today}} = \pi\gamma\left(\frac{l_0}{L}\right)^2 \left(\frac{E}{E_P}\right)^2 \approx 10^{-122}\left(\frac{E}{E_P}\right)^2 .
    \label{eq:dvg_today}
\end{equation}
For a $100\,\mathrm{TeV}$ photon ($E/E_P \sim 10^{-14}$) traversing $D \sim L \sim 10^{26}\,\mathrm{m}$, this implies a time delay $\Delta t_{\mathrm{today}} \sim 3 \times 10^{-133}\,\mathrm{s}$, over 100 orders of magnitude below Fermi-LAT GRB limits~\cite{Amelino-Camelia:1997ieq,Ackermann:2009aa}. Similarly, the cumulative phase-damping exponent over $N = L/l_0$ elementary steps evaluates to $\Gamma_{\mathrm{tot}} = \frac{N}{2}\langle(b_{d,\mathrm{eff}}^j)^2\rangle_{\mathrm{today}} k^2 = 4\pi\gamma(l_0/L)(E/E_P)^2 \sim 10^{-89} \ll 1$, preserving long-distance phase coherence.

\section{Discussion and conclusions}
\label{sec:conclusions}

We have constructed a discrete formulation of quantum cosmology grounded in the translational gauge structure of TEGR. In spatially flat FLRW spacetime, we have shown that the component of each Burgers vector parallel to its hinge vanishes identically. Nevertheless, retaining the isotropic inter-hinge cross terms in the squared torsion trace yields the exact discrete gravitational action. The resulting minisuperspace reduction reproduces the classical FLRW kinetic normalization and establishes that the intensive dual-plane Burgers flux is proportional to the canonical momentum conjugate to the extensive macroscopic hinge area.

Polymer regularization of this flux reproduces the functional form of the holonomy-corrected Friedmann equation of standard LQC without introducing the Ashtekar-Barbero connection. The quadratic correction in the energy density thus acquires a teleparallel geometric origin. For ordinary matter, the resulting dynamics replaces the classical Big Bang singularity with a smooth quantum bounce.

To describe local fluctuations beyond the stationary vacuum solutions of the discrete Wheeler--DeWitt equation, we have modeled the macroscopic universe as a statistical ensemble of independent simplicial cells. Gaussian zero-point torsion fluctuations yield a finite primordial variance of the local expansion rate, regulated by the fundamental spatial and temporal scales of the lattice. Averaging these fluctuations from the Planck scale to the present Hubble radius suppresses the variance by approximately 122 orders of magnitude relative to its value at the bounce. The residual variance scales inversely with the square of the horizon radius, in agreement with the characteristic scaling of causal-set models~\cite{Sorkin:2007bd,Ahmed:2002mj}, and can be comparable to the squared Hubble rate associated with the observed cosmological
constant.

Finally, we have shown that a covariant minimal-area regulator preserves Lorentz invariance in vacuum at one loop. Our estimates indicate that the same cosmological coarse-graining mechanism suppresses both radiative Lorentz violation and quadratic photon dispersion to levels well below current observational bounds.

A distinctive feature of our formulation is that the same microscopic discreteness underlies the cosmological bounce and, through statistical coarse-graining, the suppression of both late-time torsion fluctuations and observable signatures of spacetime discreteness.

An important open question is whether the residual torsion fluctuations can act as an effective dark-energy source with an equation of state close to that of a cosmological constant. Addressing this question requires establishing their dynamical backreaction on the macroscopic cosmological evolution. Future work should also extend the present formulation to anisotropic and spatially curved geometries.

\section*{Acknowledgments}
We thank Daniel Sudarsky for discussions of radiative Lorentz invariance at the 3rd International Joint Meeting on Cosmology and Gravitation and COSMOGRAV-UTA for its support. G. Otalora acknowledges financial support from Universidad de Tarapac\'a. R. Roy acknowledges support from the PhD fellowship of the UTA--ULS--UV consortium and UTA Mayor grants 4748-26 and 4749-26.

\setlength{\bibsep}{2.0pt plus .3pt minus .3pt}
\let\path\nolinkurl
\bibliographystyle{elsarticle-num}
\bibliography{ref_Roy}
\end{document}